\documentclass[10pt,aps,pre,onecolumn,groupedaddress]{revtex4-2}

\usepackage{graphicx}
\usepackage{amsmath,amssymb}
\usepackage{pifont}
\usepackage{derivative}
\usepackage{comment}
\usepackage{quotes}
\usepackage[caption=false]{subfig}  
\usepackage{array}
\usepackage{silence}
\usepackage[
    colorlinks=true,
    linkcolor=blue,
    citecolor=blue,
    urlcolor=blue
]{hyperref}
\usepackage{setspace}
\makeatletter
\@ifundefined{@ptsize}{\def\@ptsize{0}}{}
\makeatother

\begin{document}

\onehalfspacing   

\title{Clustering-declustering dynamics of hardcore particles under the influence of stochastic active centers}

\author{Debojit Sen}
\author{Chandradip Khamrai}
\author{Sakuntala Chatterjee}
\affiliation{Department of Physics of Complex Systems, S. N. Bose National Centre for Basic Sciences, Salt Lake, Sector 3, Block JD, Kolkata 700106, India}

\begin{abstract}

We study clustering-declustering dynamics of hard core particles driven by stochastic active centers. The particles and the active centers move on two parallel lanes. The active centers stochastically switch between ON and OFF states. While in OFF state they have no influence on the particles, in ON state they act as attractors and attempt to draw the nearby particles towards themselves. The stochastic switching between ON and OFF states results in repeated formation and breakup of particle clusters. To understand this dynamics we first consider the simple limit of a single active center and zero switching rate. Our analytical calculations and numerical simulations in this case show three distinct cluster growth regimes: linear growth at early times, diffusive growth at intermediate times and saturation at late times. We have also been able to analytically derive the two time-scales that separate these three regimes and verify this by showing scaling collapse of the simulation data. Many of these results remain valid even in the more general case of multiple active centers with finite switching rates. We provide physical explanations for those results where deviations are observed.

\end{abstract}

\maketitle

\section{Introduction}
\label{sec:Intro}

Nonequilibrium statistical physics is often used to describe a wide range of biological systems that operate far from thermodynamic equilibrium \cite{phillips2012physical, frauenfelder1999biological, jackson2006molecular, pebay2016molecules, amar2011new, fang2019nonequilibrium, demirel2007nonequilibrium, seifert2012stochastic}. A large variety of biological phenomena starting from the level of sub-cellular length scale \cite{annurev:/content/journals/10.1146/annurev.physchem.58.032806.104532,doi:10.1126/science.1134404} to collective effects involving multicellular systems \cite{annurev:/content/journals/10.1146/annurev-conmatphys-031119-050611,Hakim_2017} has been studied using tools of nonequilibrium statistical physics \cite{nelson2014biological,berg2025random}. One such system which has received significant research attention lately, is clustering of plasma membrane components like lipids and proteins driven by the activity of actomyosin network inside the cell \cite{goswami2008nanoclusters, van2009hotspots, hancock2006lipid, lingwood2010lipid, gowrishankar2012active}. Integrin protein, besides being crucial in a lot of cellular processes like cell adhesion, migration, or transmitting ligand signals into the cell to regulate growth etc. \cite{moreno2014signalling, hynes2002integrins, campbell2011integrin}, also plays an important role in the clustering of lipids and proteins on the plasma membrane of the cell \cite{kalappurakkal2019integrin, raghupathy2015transbilayer, simons1997functional}.

An integrin molecule has two different conformations, known as high-affinity state, and low-affinity state. In the high-affinity state, integrin binds to the extra-cellular matrix (ECM) which causes local deformation in the plasma membrane \cite{sun2016integrin,li2017integrin,paszek2009integrin}. The surrounding actin network reorganizes into aster-like arrangements just beneath the deformed membrane and drags the lipid molecules towards the center of the deformation where integrin-ECM bond has formed \cite{kalappurakkal2019integrin, raghupathy2015transbilayer, simons1997functional, sharma2004nanoscale, doherty2009graf1, sens2011microphase, das2016phase, chhabra2007many, edidin2006switching, bidone2019coarse, rossier2012integrins, ivaska2012unanchoring}. In the high-affinity conformation therefore, integrin facilitates lipid clustering. In the low-affinity state, on the other hand,  integrin does not form a stable bond with ECM and moves diffusively on the plasma membrane \cite{doherty2009mechanisms,trimble2015barriers}. Integrin molecules stochastically switch between these two conformations, resulting in repeated clustering and declustering of lipids.

Motivated by this, we formulate a simple model to capture clustering-declustering phenomenon driven by a stochastic switch. Without getting into several levels of complexity present in the actual biological system, we aim to capture this phenomenon within the simplest possible setting such that the description remains general and can be applied to other systems too where similar phenomenon might be present. Our model is defined on a two-lane system, on which two different species of objects or entities perform single file motion. We describe these species as `active centers' and `particles'. For the sake of simplicity, all other interactions among the members of the same species, except hard core exclusion, are neglected. On one lane, active centers move and stochastically switch between an ON state and OFF state. In the OFF state they perform single file diffusion in the lane but in the ON state an active center stops moving and creates a zone of influence around its position. We call it an `active zone' which influences the motion of particles in the second (parallel) lane. Away from any active zone, the hard core particles in the second lane perform unbiased diffusion, but when they are in the proximity of an active zone, their motion is biased towards the center of the zone.

We find rich clustering dynamics in our simple model. Our numerical simulations show that particles tend to form clusters in the active zones. When an active center switches to an OFF state, the active zone disappears and the cluster also gradually disperses. A new cluster may develop in another active zone which may have formed at another location. In presence of multiple active centers in the system, the active zones may overlap and sometimes they may even compete with each other to attract particles. To analyze the dynamics of cluster formation in the system, first we investigate a particularly simple limit where a single active center is present which always remains in the immobile ON state. We have been able to perform analytical calculations in this limit which match with our Monte Carlo simulation results. Starting from a randomly disordered state, we monitor the growth of particle cluster with time. We find three distinct growth regimes. At short times, the cluster grows linearly, at intermediate times it grows diffusively before it saturates at late times. By writing down the master equation for the cluster size distribution and solving for the first moment, the initial linear growth can be explained. The diffusive growth at intermediate times can be explained from current fluctuations in a semi-infinite open chain symmetric exclusion process which has been recently solved exactly in \cite{PhysRevLett.133.117102, sharma2024large, 10.21468/SciPostPhys.17.2.033}. We also obtain analytical expressions for the two time-scales that separate these three time regimes. With the help of these time-scales we are able to formulate a scaling theory for cluster growth which we verify against numerical simulations.

Although above results are derived for the simple limit when there is only one active zone in the system which remains immobile, we find that most of these results hold even in presence of stochastic switching or multiple moving active centers in the system. We find that as long as the density of the active centers remains small, such that active zones hardly overlap, the scaling description of cluster growth remains valid. For large density of active centers when their active zones heavily overlap, the initial growth of the cluster still remains linear but the diffusive growth at intermediate times is not seen. We argue that in this case the system can not be mapped onto a symmetric exclusion process on a semi-infinite open chain anymore.

In the next section, we describe our model. In Sec.~\ref{sec:PASO} we present our simulation results and analytical calculations for a single active center always ON at the origin. In Sec.~\ref{sec:SASS} we discuss the case of a single active center that is static but switches stochastically between ON and OFF states. In Sec.~\ref{sec:MAC} we consider the moving active center cases in both dilute and overlapping limit. In Sec.~\ref{sec:CC}, we present our conclusions.

\section{Description of the Model}
\label{sec:LP}

\begin{figure}[htbp]
\centering
\includegraphics[width=0.7\linewidth]{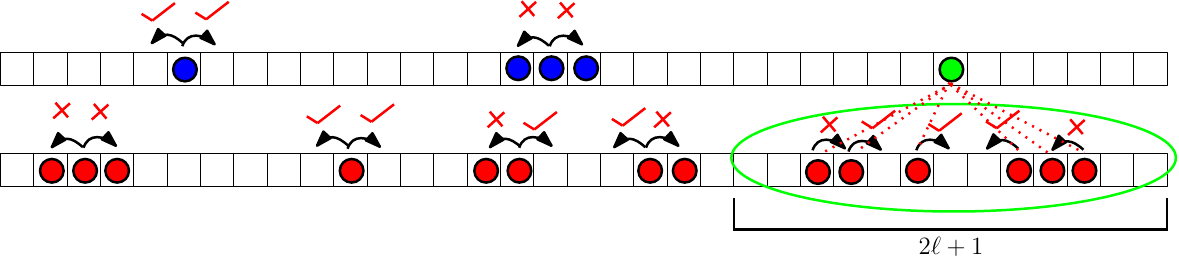}
\caption{Active centers are in the upper lane in ON (green) and OFF (blue) state. In OFF state they perform single file diffusion. In ON state they are immobile and create an active zone of length {\color{blue}{$2 \ell+1$}} (marked by green outline). Particles (red) move in the lower lane. Outside the active zone they perform single file diffusion and inside the active zone they move towards the center of the zone. In both lanes hopping attempts which are rejected due to hard core constraint are shown by a cross mark, and allowed moves are shown by a tick mark.}
\label{fig:model}
\end{figure}

Our model is defined on two parallel lanes or one dimensional lattices, each of length $L$. We assume periodic boundary condition. Two different species of objects move on two lanes. For one species we use the name `active centers' and we simply refer
the other species as `particles'. We assume hard core exclusion between members of the same species. The active centers can stochastically switch between an ON state and an OFF state with rate $\omega$. In the ON state an active center remains immobile and creates an active zone around its position. This active zone extends up to $\ell$ lattice sites on either side of the active center. When the active center switches to an OFF state, its active zone disappears and the active center starts moving diffusively along the lattice, while obeying hard core constraint with other active centers in the lane. We use $N_a$ to denote the total number of active centers in the system. The particles perform single file diffusion in the second lane except when they enter an active zone (see Fig. \ref{fig:model}) in which case they move towards the center of the zone, {\sl i.e.} towards the site directly beneath the position of the ON active center. In other words, the particles in the second lane execute symmetric exclusion process outside active zone, and inside an active zone they execute totally asymmetric simple exclusion process biased towards the center. In case the active zones overlap, a particle is attracted towards the nearest active center. We denote the density of particles as $\rho$. Unless otherwise mentioned, we have used $L=2048$, $\omega = 0.001$ here. However, the effect of large values of $\omega$ has been discussed in Appendix~\ref{app:omega}.
All our data have been averaged over at least $10^4$ histories.

\section{Single active center fixed at the origin}
\label{sec:PASO}

\begin{figure}[htbp]
 \centering
   \includegraphics[width=0.5\linewidth]{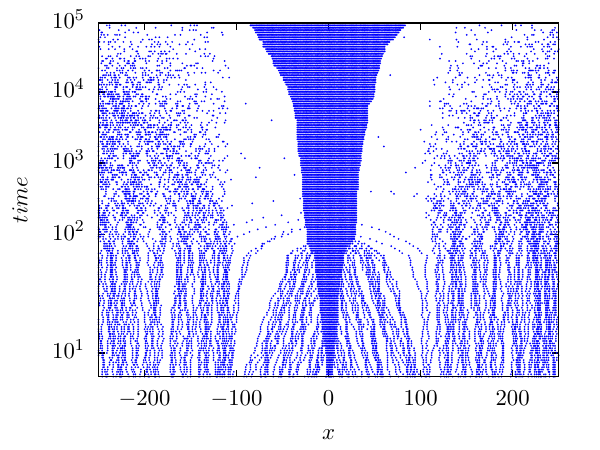}
   \caption{ Time evolution of the system from a random initial configuration, shown with time on the y-axis and distance on the x-axis. Here, $\rho$ is $0.25$ and $\ell$ is $100$.}
   \label{fig:config}
\end{figure}

In this section we consider the simplest case when there is a single active center which is always in the ON state. Since no diffusion is possible in the ON state, the active center is always fixed at a particular site. Without any loss of generality we choose that site as the origin. Within a distance ${\ell} $ on both sides of the origin, the hardcore particles show a biased motion towards the origin, and everywhere else on the lattice they perform diffusion. Starting from an initially disordered configuration, we show the time-evolution of the system in Fig. \ref{fig:config}. At early times, the particles inside the active zone are driven towards the center and a cluster starts growing from there. As time goes on, all particles in the active zone become part of the cluster and the growth slows down at this stage. For the cluster to grow any further, particles from the diffusive region need to enter the active zone and join the cluster. The cluster grows at a slower rate in this case. Moreover, since the active site never turns off, a particle can never leave the active zone. As more and more particles enter the active zone, a depletion region is created outside it. Finally for sufficiently large times, the active zone is fully occupied by particles and the cluster size saturates. In Fig. \ref{fig:config} we show time-evolution of a typical configuration, where the different stages of the cluster growth and formation of depletion region is clearly seen. 

\begin{figure}[htbp]
 \centering
 \subfloat[]{%
   \includegraphics[width=0.45\linewidth]{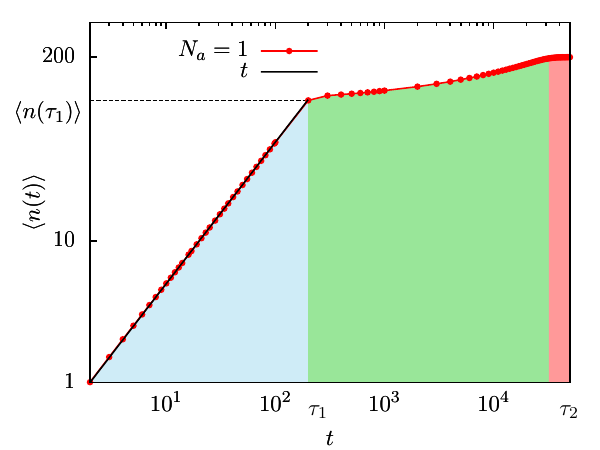}%
   \label{fig:nt}
 }
 \hspace{0.04\linewidth}
 \subfloat[]{%
   \includegraphics[width=0.45\linewidth]{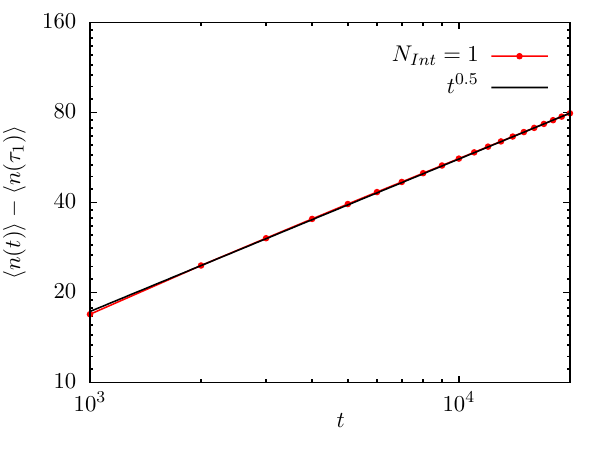}%
   \label{fig:Sat_Diff_ON}
 }
 \caption{Cluster size $\langle n(t) \rangle$ as a function of time.  (a) Three distinct regimes are visible in the log-log scale: early-time linear growth (blue), diffusive growth at intermediate times (green), and late-time saturation (red) characterized by two timescales $\tau_1$ and $\tau_2$. (b) Diffusive growth in the intermediate regime. Here $\ell=200$ and $\rho=0.5$ in this case.} \label{fig:Regimes_ON}
\end{figure}

To obtain a more quantitative idea about the clustering phenomenon in early times, intermediate times and late times, we plot in Fig. \ref{fig:nt} the mean cluster size $\langle n(t) \rangle$ in the active zone as a function of time $t$. To be more specific,  $\langle n(t) \rangle$ denotes the mean number of occupied sites between the active center and the nearest empty site at time $t$. Our data show that at small times $\langle n(t) \rangle \sim t$. This linear growth continues up to a time $\tau_1$ which denotes the time taken for all particles initially present in the active zone to join the cluster. As we show in the subsection \ref{sec:linear} below, $\tau_1$ depends on system parameters like $\rho$, $\ell$, etc. Further growth of $\langle n(t) \rangle$ for $t > \tau_1$ is contingent upon arrival of other particles in the active zone. Our data in Fig. \ref{fig:Sat_Diff_ON} (main plot) show $\langle n(t) \rangle \sim \sqrt{t}$ in this regime. Finally, when the cluster is almost as big as the size of the active zone, the diffusive growth stops and $\langle n(t) \rangle$ saturates to its final value $\ell$. The time till which diffusive growth continues is denoted as $\tau_2$ and in Sec. \ref{sec:diffusive} we discuss more details about this time-scale. For $t > \tau_2$, growth stalls and the system saturates. In the remaining part of this section, we study in details the clustering phenomenon in early time, intermediate time and late time.

\subsection{Linear growth at early times}
\label{sec:linear}

\begin{figure}[htbp]
 \centering
\subfloat[]{%
   \includegraphics[width=0.4\linewidth]{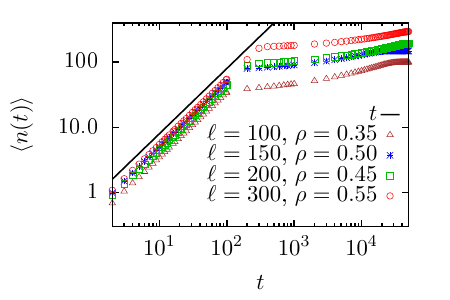}%
   \label{fig:Unscaled_AR_ON}
 } 
 \subfloat[]{%
   \includegraphics[width=0.4\linewidth]{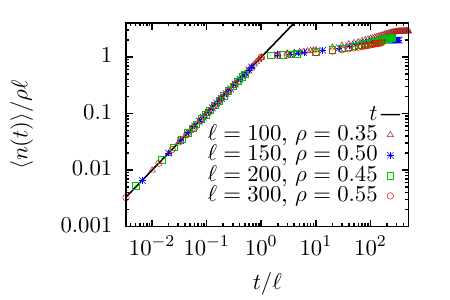}%
   \label{fig:Scaled_AR_ON}
 }
  \caption{ Scaling behavior at small $t$: (a) Unscaled plots for different $\ell$ and $\rho$. (b) Scaled plots. Here, $\tau_1$ scales linearly with $\ell$ whereas $\langle n(t=\tau_1) \rangle$ is proportional to $\rho\ell$.}
 \label{fig:Scaling_AR_ON}
\end{figure}

In this subsection we analytically derive the linear growth of cluster size at early times. Starting from an initially disordered state, the average number of particles in the active zone at $t=0$ is $2\rho \ell$. These particles are uniformly distributed in the active zone and it takes time $\tau_1$ for all these particles to line up in a single cluster. Let $P(n,t)$ be the probability that at time $t$ the number of particles between the active center and the nearest empty site is $n$. Since the active center is always in the ON state, the particles in the active zone can only move towards the center, as long as the hard core constraint is satisfied. This means $n$ cannot decrease with time. For $n > 0$ the time-evolution equation for $P(n,t)$ can be written as 
\begin{equation}
\frac{d}{dt} P(n,t) = \rho P(n-1,t) - \rho P(n,t)
\label{eq:nt}
\end{equation}
and for $n=0$ 
\begin{equation}
\frac{d}{dt} P(0,t) = - \rho P(0,t)
\label{eq:n0t}
\end{equation}
Since $\langle n(t) \rangle = \sum_n n P(n,t)$ it is easy to see from the above equations that the time-evolution of $\langle n(t) \rangle$ satisfies 
\begin{equation}
    \frac{d}{dt} \langle n(t) \rangle = \rho \sum_n P(n,t) =\rho
    \label{eq:rhot}
\end{equation}
from which linear growth of $\langle n(t) \rangle$ follows. Also, the time $\tau_1$ till which this linear growth continues is given by the time needed for $\langle n(t) \rangle$ to reach the value $\rho \ell$, which means $\tau_1 = \ell$. We explicitly verify this from our data in Fig. \ref{fig:Scaling_AR_ON} where for different values of $\rho$ and $\ell$ we find scaling collapse in the early time regime. Note that the cluster boundary can also be described as a macroscopic shock, separating a region of density $1$ and density $\rho$. The shock velocity is then given by the ratio of current difference and density difference, from which Eq. \ref{eq:rhot} directly follows. 

\subsection{Diffusive growth at intermediate times}
\label{sec:diffusive}

\begin{figure}[htbp]
 \centering
 \subfloat[]{%
   \includegraphics[width=0.40\linewidth]{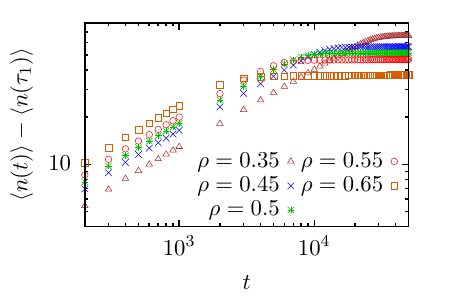}%
   \label{fig:Unscaled_Density_Diff_ON}
 }
 \subfloat[]{%
   \includegraphics[width=0.40\linewidth]{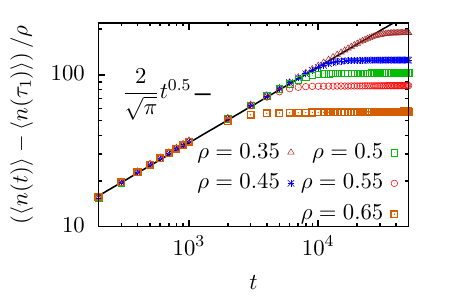}%
   \label{fig:Scaled_Density_Diff_ON}
 } 
\caption{Average number of particles entering the active zone and joining the cluster at intermediate $t$ for different $\rho$ when $\ell$ is fixed at $100$. (a) Unscaled plots for different $\rho$. (b) When the average number of absorbed particles is scaled by $\rho$, the data show scaling collapse in the growth region and the scaling function matches quantitatively with our calculation.}
 \label{fig:Scaling_Diff_ON_Density}
\end{figure}

\begin{figure}[htbp]
 \centering
 \includegraphics[width=0.45\linewidth]{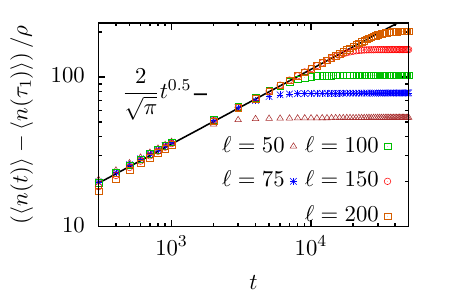}
 \caption{Growth of $\langle n(t) \rangle$ at intermediate time does not depend on $\ell$, in agreement with Eq.~\ref{eq:sqrt}. Here $\rho$ is kept fixed at $0.5$.}
\label{fig:Scaling_Diff_ON_AR}
\end{figure}

For $t > \tau_1$ when all particles available in the active zone have joined the cluster, the linear growth stops. In order for the cluster size to increase further, particles which are performing single file diffusion in the remaining part of the lattice, must enter the active zone and join the cluster. Since no particle can leave the active zone once they enter it, the problem maps onto a symmetric exclusion process with absorbing boundary condition. A related system has been extensively studied recently \cite{PhysRevLett.133.117102, sharma2024large, 10.21468/SciPostPhys.17.2.033} where a symmetric exclusion process was considered on a semi-infinite chain which is connected to a reservoir at one end. The absorbing boundary condition corresponds to the limit when the density of particles inside the reservoir is zero. It was shown \cite{PhysRevLett.133.117102} that the average number of absorbed particles (or average time-integrated current) grows with time as $\sqrt{t} \psi'(0)$ where $\psi (\lambda)$ is the cumulant generating function given by 
\begin{equation}
    \psi (\lambda) = \frac{1}{2\sqrt{\pi}} \sum_{k=1}^\infty \frac{[ 4 \rho (1-e^{-\lambda}) (1+\rho e^{-\lambda}-\rho)]^k}{k^{3/2}} \label{eq:psi}
\end{equation}
It is easy to see from Eq. \ref{eq:psi} that $\psi ' (\lambda) \big |_{\lambda=0} = \dfrac{2 \rho} {\sqrt{\pi}}$. Therefore, average number of particles which enter the active zone for $t > \tau_1$ is given by 
\begin{equation}
    \langle n(t) \rangle - \langle n(\tau_1) \rangle = \frac{2 \rho \sqrt{t}}{\sqrt{\pi}} \label{eq:sqrt}
\end{equation}
We check this exact result against our numerics in Fig.~\ref{fig:Scaling_Diff_ON_Density} and Fig.~\ref{fig:Scaling_Diff_ON_AR}. Note also that after entering the active zone, these particles still need to cover a distance $\sim (1-\rho) \ell$ to join the particle cluster. But the time needed for this ballistic transport is negligible compared to their arrival time in the active zone. This is why the cluster growth in this regime remains independent of $\ell$. In Fig. \ref{fig:Scaling_Diff_ON_AR} we explicitly verify this claim.

\begin{figure}[htbp]
 \centering
   \includegraphics[width=0.40\linewidth]{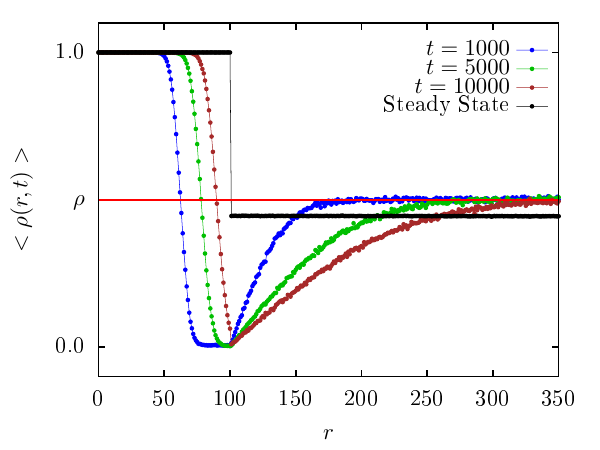}
   \caption{Density profile at different times for a single active center that remains permanently on at the origin. The depletion region, where the local density is less  than the global density, extends significantly beyond the active radius. Here $\rho=0.5$ and $\ell=100$.}
   \label{fig:Depletion}
\end{figure}

To gain further insight into the system, we measure the density profile at few different $t$ values (Fig. \ref{fig:Depletion}). For small distance from the active center, the density remains $1$ and then it drops sharply to a low value before slowly increasing again and saturating to bulk density $\rho$ at a large distance. In other words, just beyond the particle cluster a depletion zone is created in the system where the density remains significantly lower than the average. The position and the width of the depletion zone changes with $t$. However, in the very long time limit when the system has reached steady state, the active region remains fully occupied and the rest of the system has a homogeneous distribution of particles.

\subsection{Saturation at late times}
\label{sec:saturation}

\begin{figure}[htbp]
 \centering
 \subfloat[]{%
   \includegraphics[width=0.40\linewidth]{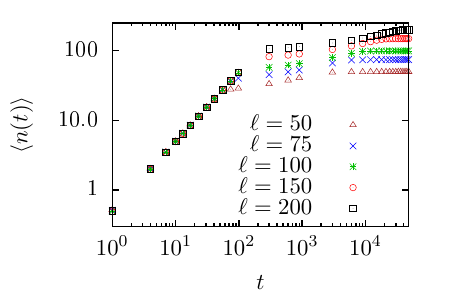}%
   \label{fig:Unscaled_Density_Sat_ON}
 }
 \subfloat[]{%
   \includegraphics[width=0.40\linewidth]{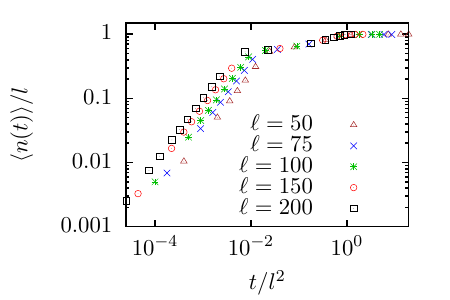}%
   \label{fig:Scaled_AR_Sat_ON}
 }  
 \caption{Scaling behavior of $\langle n(t) \rangle$ at large $t$: (a) Unscaled plots for different $l$ when $\rho$ is fixed at $0.5$. (b) Scaled plots. Here, the saturation time $\tau_2$ scales as $\ell^{2}$ whereas saturation value is proportional to $\ell$.}
 \label{fig:Sat_AR_ON}
\end{figure}

\begin{figure}[htbp]
 \centering
 \subfloat[]{%
   \includegraphics[width=0.40\linewidth]{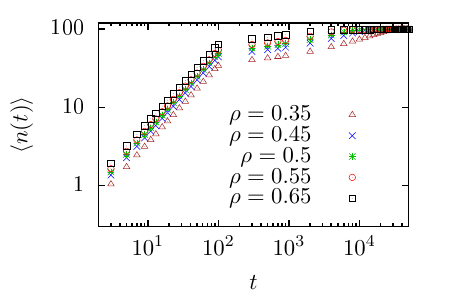}%
\label{fig:Unscaled_Density_Sat_ON_Again}
 }
 \subfloat[]{%
   \includegraphics[width=0.40\linewidth]{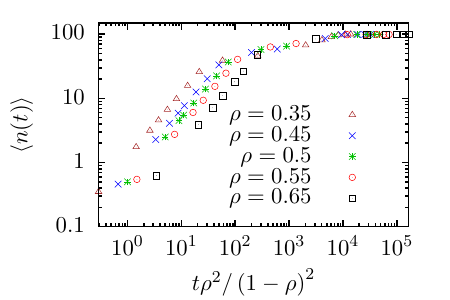}%
   \label{fig:Scaled_Density_Sat_ON}
 }  
 \caption{Scaling behavior of $\langle n(t) \rangle$ at large $t$: (a) Unscaled plots for different $\rho$ when $\ell$ is fixed at $100$. (b) Scaled plots. Here, the saturation time $\tau_2$ scales as $\dfrac{(1-\rho)^2}{\rho^2}$.}
 \label{fig:Sat_AR_Density}
\end{figure}

The diffusive transport in the intermediate time regime continues as long as the cluster size remains below $\ell$. After $\langle n(t) \rangle$ reaches the value $\ell$ the cluster growth stops and $\langle n(t) \rangle$ saturates. From Eq. \ref{eq:sqrt} it is easy to see that the saturation time $\tau_2$ has the form
\begin{equation}
    \tau_2 = \frac{\pi \ell^2(1-\rho)^2}{4 \rho^2}.
\end{equation}
In Fig. \ref{fig:Sat_AR_ON} we verify this scaling form for fixed $\rho$ and different values of $\ell$. Keeping $\ell$ fixed, when we vary $\rho$ we find saturation times for different curves coincide when $t$ is scaled by $\tau_2$ (see Fig. \ref{fig:Sat_AR_Density}). 

\section{Static active center switching between ON and OFF states }
\label{sec:SASS}

In the previous section we considered a static active center which always remains in the ON state. This was a particularly simple limit which allowed us to analytically calculate the behavior of $\langle n(t) \rangle$ in different time regimes. We will see below how far these results remain valid as we consider more general cases like multiple active centers switching stochastically between ON and OFF states, and moving around in the system, etc. As a first step in that direction, we consider in this section, the case where the active center stochastically switches between ON and OFF states, while remaining fixed at a position. Although in our model described in Sec. \ref{sec:LP} active center diffuses around in the OFF state, we first study here the effect of switching and then in the next section we will include their mobility.

\begin{figure}[htbp]
 \centering
\subfloat[]{%
   \includegraphics[width=0.4\linewidth]{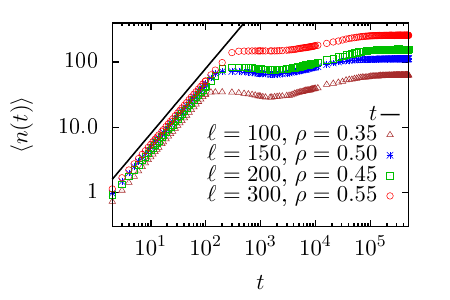}%
   \label{fig:Unscaled_Switch}
 } 
 \subfloat[]{%
   \includegraphics[width=0.4\linewidth]{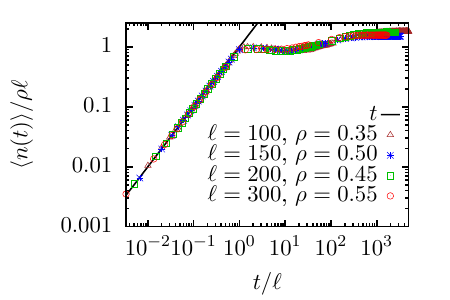}%
   \label{fig:Scaled_Switch}
 }
  \caption{ Scaling behavior at small $t$ for a single, static and switching active center: (a) Unscaled plots for different $\ell$ and $\rho$. (b) Scaled plots. Here, $\tau_1$ scales linearly with $\ell$ whereas $\langle n \rangle$ is proportional to $\rho\ell$.}
 \label{fig:Scaling_Switch}
\end{figure}

\begin{figure}[htbp]
 \centering
\subfloat[]{%
   \includegraphics[width=0.4\linewidth]{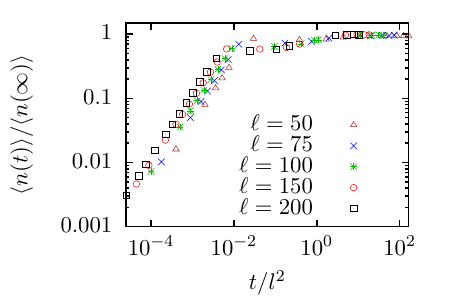}%
   \label{fig:Scaled_AR_Switch_Late}
 } 
 \subfloat[]{%
   \includegraphics[width=0.4\linewidth]{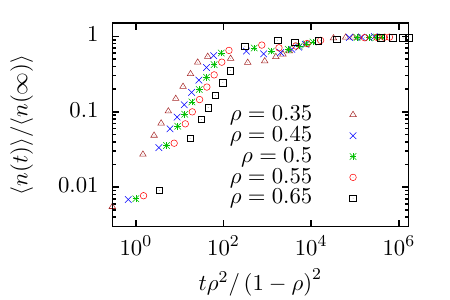}%
   \label{fig:Scaled_Density_Switch_Late}
 }
  \caption{ Scaling behavior at large $t$ for a single, static and switching active center: (a) Scaled plots for different $\ell$ with $\rho$ fixed at $0.5$. (b) Scaled plots for different $\rho$ with $\ell$ fixed at $100$. Here, $\tau_2$ scales as $\dfrac{\ell^2(1-\rho)^2}{\rho^2}$ and the cluster size $\langle n (t) \rangle$ is scaled by its steady state value.}
 \label{fig:Scaling_Density_Switch_Late}
\end{figure}

For a switching rate $\omega$ small enough such that in the early time regime almost no switching takes place, the behavior is expected to be similar to what was observed in Sec. \ref{sec:linear}. Our data in Fig. \ref{fig:Scaling_Switch} indeed show that the average cluster size follows a linear growth $\langle n(t) \rangle = \rho t$ which continues $t = \tau_1 = \ell$. However, as $t$ increases, switching events take place. When the active center switches to an OFF state, the particles in its neighborhood do not experience any bias towards the center and move diffusively instead. The compact cluster which had formed earlier, now becomes porous with holes getting in. $\langle n(t) \rangle$, which measured the average number of occupied sites between the active center and the nearest hole, stops growing for $t \sim 1/ \omega$ and may even show a declining trend (Figs.~\ref{fig:Scaled_Density_Switch_Late} and~\ref{fig:decline_fig}). The declining trend is most prominent for low values of $\rho$, when the particles are able to diffuse faster during the OFF state. When the active center switches back to the ON state, few particles which had drifted off the cluster quickly rejoin the cluster provided they did not leave the active zone. New particles also enter the active zone from the bulk of the system via diffusion and join the cluster. When $\omega$ becomes very large, such that $1/\omega < \tau_1$ then the linear growth at early time and declining trend at intermediate times, show slightly different behavior. In Appendix \ref{app:omega} we discuss this in detail.

Note that the dynamics of the system in this time regime can not be described anymore by a symmetric exclusion process connected to a reservoir as done in \cite{PhysRevLett.133.117102} and used in the previous section. Although the bulk of the system still shows symmetric exclusion, when the active zone is ON, particles can only enter the zone, while they can enter or exit the zone when it is OFF. This is different from the way particle exchange with the reservoir takes place in \cite{PhysRevLett.133.117102}. Also, the mean cluster size is not same as the average cumulative current in this case since particles can be present inside the active zone and yet remain disjoint from the cluster (especially when the active center is OFF). However, for  $t \gg 1/\omega$ when multiple switching events have taken place, it is possible that the different exchange dynamics between the active zone and bulk region during the ON and OFF states can be ignored and some effective injection rate and exit rate with a reservoir can be defined. In this time range one might expect the formalism developed in \cite{PhysRevLett.133.117102} to be applicable in our system and the average cluster size should grow diffusively. In our data the diffusive regime can not be seen very clearly since $t$ values are large enough for the late time saturation to take effect. But the saturation time-scale $\tau_2$ shows similar dependence on $\rho$, $\ell$ as seen earlier in Sec. \ref{sec:saturation}. In Fig. \ref{fig:Scaling_Density_Switch_Late} we show the scaling collapse of the saturation time-scale.

$\langle n(t) \rangle$ saturates for $t \gtrsim \tau_2$ but the saturation value is smaller than $\ell$. This happens because the active center keeps switching between the ON and OFF states and even if the active zone is completely full, as soon as the transition to OFF state happens, few particles from the edge of the cluster (which are also near the edge of the active zone) will diffuse away resulting in a smaller cluster. When averaged over a large number of ON and OFF periods, the saturation value of $\langle n(t) \rangle$ drops below $\ell$ for this reason. In Fig. \ref{fig:Scaling_Density_Switch_Late} we rescale $\langle n(t) \rangle$ by its saturation value to show the scaling behavior of $\tau_2$.

\section{Mobile Active Centers}
\label{sec:MAC}

In this section we study the case of multiple active centers which independently switch between ON and OFF states. As explained in Sec. \ref{sec:LP}, the active centers remain immobile in their ON state and perform single file diffusion in their OFF state. We start with an initial condition where all active centers are ON at $t=0$. For $ t \lesssim \tau_1 \ll 1/\omega$ each active zone contains one compact cluster. For larger $t$, some of the active centers switch to OFF state and start diffusing. When $N_a$ is small, the active centers are very far away from each other. Hence, in their OFF state, they act as independent, unbiased random walkers, performing ordinary diffusion. The average lifetime of the OFF state is $\sim 1/\omega$ and hence the typical displacement $\delta$ of the active centers during this period is $\sim 1/\sqrt{\omega}$. For sufficiently large $N_a$, the average separation between neighboring active centers is small and the centers perform single-file diffusion in their OFF state, where the movement of the active centers are restricted due to hardcore exclusion.  Therefore, for large $N_a$ typical displacement of an active center during the OFF period $\delta$ goes as $\sim1/\omega^{1/4}$. Therefore, at the time of the next switching event when the center goes from OFF to ON state and starts attracting particles again, the typical position of the active center is $\delta$ distance away from its initial position around which the particle cluster was built. The new position of the active center is shifted towards the edge of the cluster by an amount $\delta$ and hence the active center experiences an asymmetric distribution of particles when it switches back to the ON state.

\begin{figure}[htbp]
    \centering
    \includegraphics[width=0.4\linewidth]{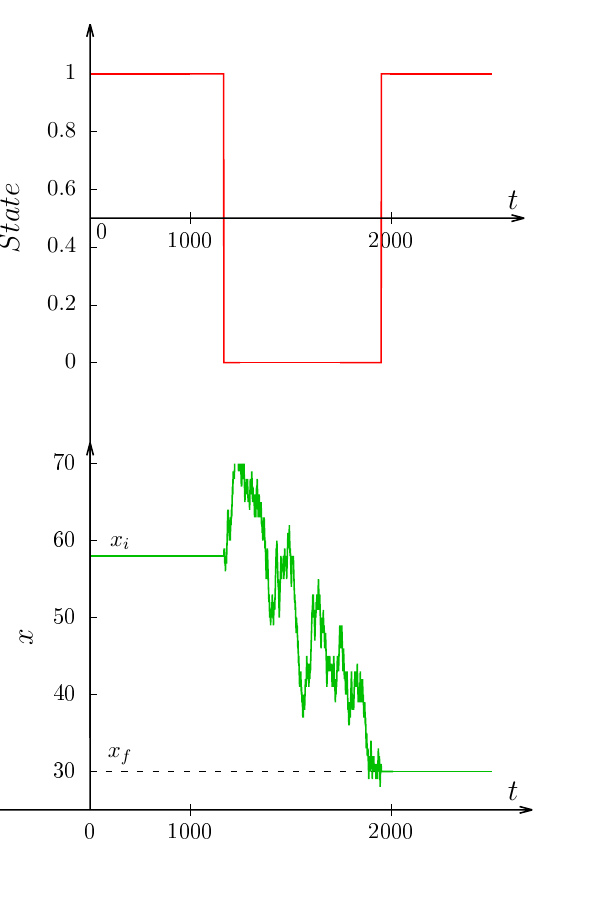}
    \caption{Top panel: Active center switches from ON to OFF state and then back to ON state. Bottom panel: Position of the active center as a function of time. During ON period active center does not move but during OFF period it performs random walk. At the end of the OFF period it reaches a position $x_f$. The net displacement $(x_f -x_i)$ is negative. Therefore, in this case $z=-(x-x_f)$.}
    \label{fig:z_convention}
\end{figure}

\begin{figure}[htbp]
    \centering
    \includegraphics[width=0.4\linewidth]{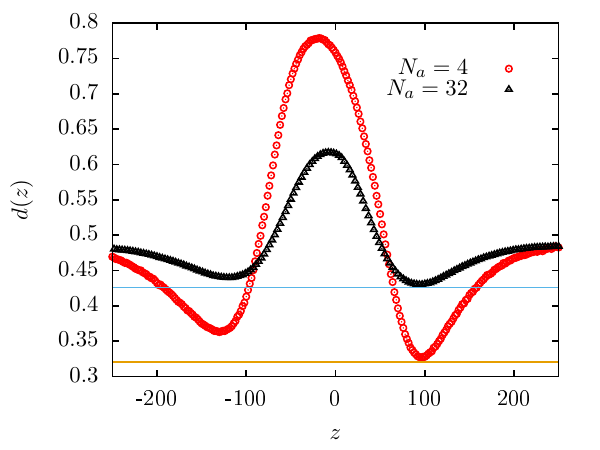}
    \caption{ Plot of density profile $d(z)$ vs $z$ where $z$ is a distance variable which takes the direction of the active center's movement during its OFF period as the positive direction. The asymmetry of the density profile about the origin is measured at the end of the first OFF period. When the active zones do not overlap $(N_a=4)$, the asymmetry is prominent (see the yellow reference line). When active zones heavily overlap $(N_a=32)$, this asymmetry reduces (see the blue reference line). Here, $\ell$ is $100$ and $\rho = 0.5$.}
    \label{fig:asymm}
\end{figure}

To quantify this asymmetry we define a quantity $d(z)$ that denotes the probability to find a particle at a distance $z$ from the active center where $z$ is positive in the direction of the OFF-period displacement of the active center and is negative in the opposite direction. In other words, if the active center had moved leftward from its initial position when it was OFF, then $z$ is positive for all points situated on its left and $z$ is negative for all points on its right. If $x_i$ and $x_f$ are the initial and final positions of the active center during its OFF period (Fig.~\ref{fig:z_convention}), for any particle at position $x$, the corresponding $z$ is defined as $z=\left| x - x_f \right| sgn\left( x_f - x_i \right)$. In Fig. \ref{fig:asymm} we show the plot for $d(z)$ for two different values of $N_a$. We find that for small $N_a$ the asymmetry in $d(z)$ for positive and negative $z$ is seen clearly. The peak of $d(z)$ does not occur at $z=0$, but at a negative $z$, {\sl i.e.} closer to the initial position of the active center. From this peak value $d(z)$ falls off rapidly for $z > 0$ and relatively slowly for $z < 0$. These observations indicate that during its second ON state, the active center has fewer particles in one half of the active zone and more particles in the other half. This is consistent with our argument presented in the previous paragraph. 

However, for large $N_a$ the asymmetry in $d(z)$ is much less pronounced. In this case the movement of the active centers is more restricted because of hard core exclusion among them. Moreover, the active zones heavily overlap. This means even if one particular active center has moved towards the edge of the particle cluster it had created around its initial position, it may still be in close proximity of particles in the neighboring active zone. This effect weakens the asymmetry.

The difference between overlapping and non-overlapping active zones can also be seen in the cluster size distribution $P(n)$ around an active center in steady state (see Fig. \ref{fig:CSD}). Since the active centers move around in the system they can sometimes pass through stretches which are sparsely populated by particles. $n$ can take small values in such situations. At other times the active zones may be partially filled resulting in moderate $n$ values. The distribution $P(n)$ therefore extends over a large range of $n$ values. For small $N_a$ we find a distinct peak of $P(n)$ at $n=2\ell$ which corresponds to a fully filled active zone. However, when $N_a$ is large then active zones heavily overlap and compete for particles. In this situation, a fully populated active zone cannot form easily. The peak of $P(n)$ at $n=2 \ell$ goes away in this case. In the remaining part of this section we will separately consider the cases of small and large $N_a$ and study the growth dynamics of $\langle n(t) \rangle$ for different time regimes.

\subsection{Low Density of Active Centers}
\label{sec:MNL}

\begin{figure}[htbp]
 \centering
\subfloat[]{%
   \includegraphics[width=0.4\linewidth]{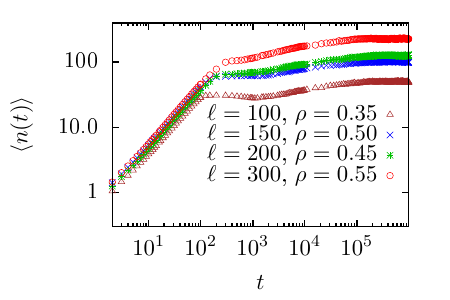}%
   \label{fig:Unscaled_Dilute_Moving}
 } 
 \subfloat[]{%
   \includegraphics[width=0.4\linewidth]{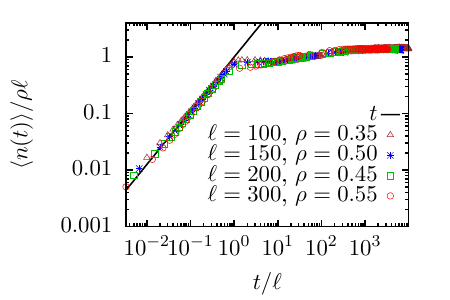}%
   \label{fig:Scaled_Dilute_Moving}
 }
  \caption{ Scaling behavior at small $t$ for a $N_a=4$: (a) Unscaled plots for different $\ell$ and $\rho$. (b) Scaled plots. Here, $\tau_1$ scales linearly with $\ell$ whereas $\langle n (\tau_1) \rangle$ is proportional to $\rho\ell$.}
 \label{fig:Scaling_Dilute_Moving}
\end{figure}

\begin{figure}[htbp]
 \centering
\subfloat[]{%
   \includegraphics[width=0.4\linewidth]{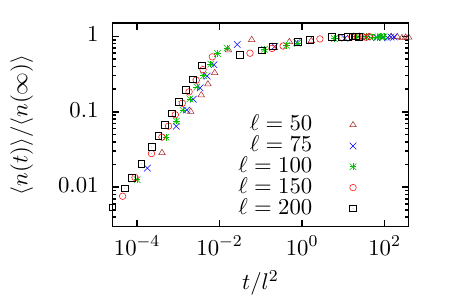}%
   \label{fig:Scaled_AR_Moving_Dilute}
 } 
 \subfloat[]{%
   \includegraphics[width=0.4\linewidth]{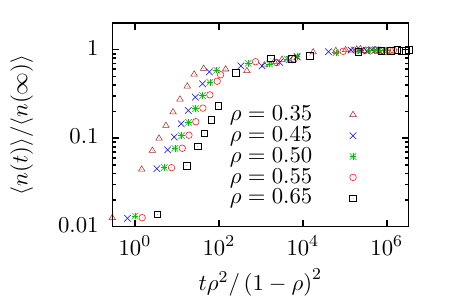}%
   \label{fig:Scaled_Density_Moving_Dilute}
 }
  \caption{ Scaling behavior at large $t$ for $N_a=4$: (a) Scaled plots for different $\ell$ and $\rho=0.5$. (b) Scaled plots for different $\rho$ and $\ell=100$. Here, $\tau_2$ scales as $\dfrac{\ell^2(1-\rho)^2}{\rho^2}$ and the cluster size, $\langle n (t)\rangle$, is scaled by its steady state value.}
 \label{fig:Scaling_Density_Moving_Dilute}
\end{figure}

In this case the mean separation between the active centers is much larger than the size of their active zones, {\sl i.e.} $L/N_a \gg 2 \ell$. Since the active zones hardly overlap in this case, the scaling behavior of $\langle n(t) \rangle$ remains same as in the case of single active center with ON-OFF switch, discussed in Sec. \ref{sec:SASS}. We present our data in Figs. \ref{fig:Scaling_Dilute_Moving} and \ref{fig:Scaling_Density_Moving_Dilute} for early time linear scaling and saturation time scaling at late times, respectively.

\subsection{High Density of Active Centers}
\label{sec:MOL}

\begin{figure}[htbp]
 \centering
   \includegraphics[width=0.5\linewidth]{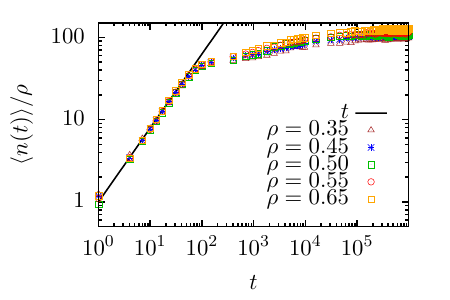}
   \caption{Scaling behavior at small $t$ for $N_a=32$ for different $\rho$ when $\ell$ is fixed at $100$. Here, $\tau_1$ is same for different $\rho$ when $\ell$ is fixed at $100$.}
   \label{fig:Scaled_Overlap_Moving_Early_Density}
\end{figure}

As the number of active centers increases, their active zones start overlapping and a very different behavior is observed in this case. The crossover happens when $L/N_a \sim 2\ell$, when the overlap just starts. In this section we present results for the heavily overlapping limit, 
$L/N_a \ll 2\ell$. A particle is attracted towards the nearest ON active center. Thus an active center in ON state cannot attract all particles within a distance $\ell$ as before. Its effective zone of influence shrinks. When we start with an initial state where $N_a$ active centers in ON state are placed randomly in the system, the mean separation between two neighboring active centers is $L/N_a$. Up to half of this distance an active center can exert its influence ({\sl i.e.} attract particles towards itself). This is true regardless of how large $\ell$ is, as long as  $L/N_a \ll 2 \ell $ is satisfied. At short times therefore all particles within a distance $L/2N_a$ from an active center cluster together. $\langle n(t) \rangle$ grows linearly and reaches a value $\rho L / 2 N_a$. In Fig. \ref{fig:Scaled_Overlap_Moving_Early_Density} we show the scaling collapse for early times for different choices of $\rho$. Although we have argued above that the size of the active zone does not affect the early time behavior, our data in Fig.~\ref{fig:Unscaled_AR_Moving_Overlap_Random} in Appendix~\ref{app:l} show that there is a weak dependence on $\ell$. This happens because of random initial placement of the active centers where in some realization there may be a separation larger than $\ell$ between a neighboring pair. Those active centers can attract all particles within their active zone and this causes the $\ell$ dependence in Fig.~\ref{fig:Unscaled_AR_Moving_Overlap_Random}. We have verified (Fig.~\ref{fig:Unscaled_AR_Moving_Overlap_Equispaced}) that if we start with an initial condition where instead of randomly placing the active centers, we place them exactly at a distance $L/N_a$, then the $\ell$ dependence goes away.

\begin{figure}[htbp]
 \centering
   \includegraphics[width=0.5\linewidth]{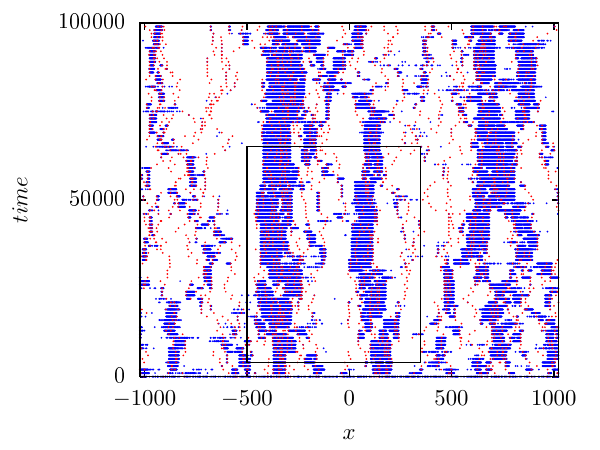}
   \caption{Time evolution of the system from a random initial configuration for multiple active centers. We have used $N_a=32$ here such that the active zones heavily overlap. Active centers are denoted by red color and particles by blue color. The rectangular region shows some events where even after an active center has turned OFF, the cluster it created, joined another cluster in  neighboring active zones. This leads to growth of average cluster size with time. Here $\rho=0.25$ and $\ell=100$.}
   \label{fig:config_moving_overlap}
\end{figure}

For $t \gtrsim 1/\omega$ some of the active centers switch to the OFF state and the particles disperse from the clusters. However, because of densely packed active zones, these particles soon find themselves in the active zone of another ON center nearby. The particle cluster already present in this new active zone grows in size once the particles from neighboring zone join the cluster. In other words, even when one cluster disintegrates, the neighboring clusters grow. In Fig. \ref{fig:config_moving_overlap} this effect is shown explicitly. As a result $\langle n(t) \rangle$ shows an increasing trend for $t \gtrsim 1/\omega$. Note that for small $N_a$ when the active centers are far apart, this effect is not present. In that case after one center turns off, the particles disperse but they do not get a chance to reach another active zone. In this time regime, our data in Fig.~\ref{fig:Scaling_Density_Switch_Late} (also see Fig.~\ref{fig:decline_fig}) and Fig.~\ref{fig:Scaling_Density_Moving_Dilute} show that $\langle n(t) \rangle$ actually shows a declining tendency because the clusters get porous.

From the above discussion, it also follows that our previous picture of symmetric exclusion process coupled to a reservoir does not remain valid here anymore. The active zones heavily overlap and the particles most of the time move under the influence of some ON active center in the neighborhood. Their motion can no longer be described as hardcore diffusion in the bulk of the lattice. As a result the diffusive growth of $\langle n(t) \rangle$ at intermediate times and consequent expression for the saturation time-scale $\tau_2$ does not hold here.

\section{Conclusions}
\label{sec:CC}

In this paper we have studied clustering-declustering phenomena of hard core particles driven by stochastically switching active centers. Studying first the simple limit of zero switching rate, we have shown analytically and numerically that the particle cluster grows linearly at early times, diffusively at intermediate times until it saturates. We have also been able to derive analytical expressions for the two time-scales that separate these three regimes. We verify these expressions by showing scaling collapse of our simulation data. Even in the more general case of non-zero switching rates and multiple mobile active centers many of these conclusions remain valid.

Interestingly, the diffusive growth of particle cluster at intermediate times can be obtained from a direct mapping of our system to a symmetric exclusion process on a semi-infinite open chain coupled to a reservoir which has received renewed research attention recently \cite{PhysRevLett.133.117102, sharma2024large, 10.21468/SciPostPhys.17.2.033}. Although in \cite{PhysRevLett.133.117102, sharma2024large, 10.21468/SciPostPhys.17.2.033} the motivation behind studying this system was purely theoretical, we have found an application of those results within our model which was motivated from a natural phenomenon observed in real biological systems. The main connection between our model and the integrin-driven (de)clustering of lipid molecules lies in one specific aspect we have used in formulating the model, {\sl viz.} stochastic ON-OFF bias experienced by the particles. We were interested in the general question, how such bias influences the clustering dynamics of the particles and we attempted to answer this question in the simplest possible set-up. Rather than modeling the detailed biochemical interactions present between integrin and lipids, we have studied a general model which may provide insights in different biological systems where similar ON-OFF bias may be present.

For future studies, some of the effects that are in the original biological system may be included. For example, integrin movement and lipid clustering takes place on the plasma membrane which has its own elastic properties \cite{roduit2008elastic, pontes2013membrane, steinkuhler2019mechanical}. It may be of interest to include this effect in our model instead of considering movement on one dimensional lattice. Moreover, in our system we have considered the dynamics of the active centers completely independent of particles.  However, in experiments it has been observed that by controlling the membrane tension or the lipid-membrane interaction one can regulate the dynamics of the integrins \cite{son2017beta1, mitchell2009clustering}. Following this line, a two-way coupling can be introduced between the active centers and the particles in our model. Clustering phenomenon in two-way coupled driven systems has been previously studied and new kind of ordered phases were observed \cite{chakraborty2016large, chakraborty2017orderedstatic, chakraborty2017ordered, PhysRevE.100.042117, khamrai2024effect, khamrai2026novel}. It will be of interest to see whether introducing a two-way coupling in our present model can give rise to novel phases.

\section{Acknowledgements}
\label{sec:ack}

We thank Kavita Jain and Tridib Sadhu for useful discussions. CK acknowledges research fellowship (Grant No. 09/0575(12571)/2021-EMR-I) from the Council of Scientific and Industrial Research (CSIR), India. SC acknowledges support from the Anusandhan National Research Foundation (ANRF), India (Grant No. CRG/2023/000159).

\appendix

\section{Effect of $\omega$ variation}\label{app:omega}

\begin{figure}[htbp]
 \centering
\subfloat[]{%
   \includegraphics[width=0.4\linewidth]{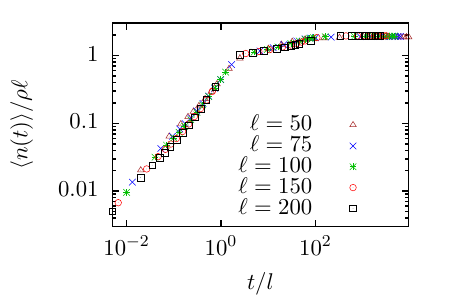}%
   \label{fig:Early_AR}
 } 
 \subfloat[]{%
   \includegraphics[width=0.4\linewidth]{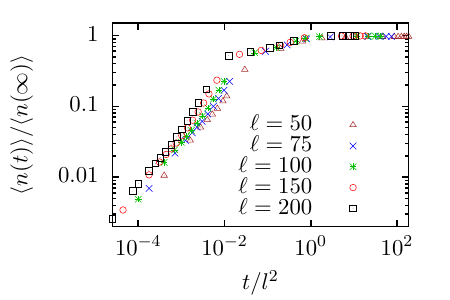}%
   \label{fig:Late_AR}
 }
  \caption{Scaling behavior for different $\ell$ when $\rho$ is fixed at $0.5$. (a) Scaling behavior of $\tau_1$ remains unchanged. (b) Scaling behavior of $\tau_2$ remains unchanged. Here $\omega=0.1$.}
 \label{fig:AR}
\end{figure}

\begin{figure}[htbp]
 \centering
\subfloat[]{%
   \includegraphics[width=0.4\linewidth]{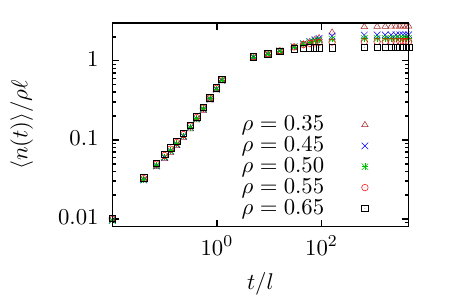}%
   \label{fig:Early_Density}
 } 
 \subfloat[]{%
   \includegraphics[width=0.4\linewidth]{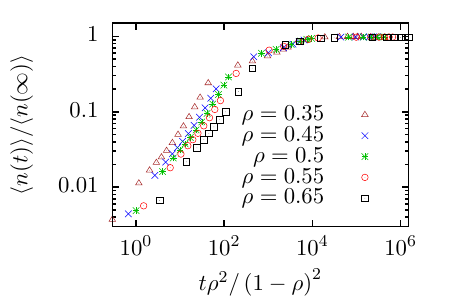}%
   \label{fig:Late_Density}
 }
  \caption{Scaling behavior for different $\rho$ when $\ell$ is fixed at $100$. (a) Scaling behavior of $\tau_1$ remains unchanged. (b) Scaling behavior of $\tau_2$ remains unchanged. Here $\omega=0.1$.}
 \label{fig:Density}
\end{figure}

\begin{figure}[htbp]
 \centering
   \includegraphics[width=0.5\linewidth]{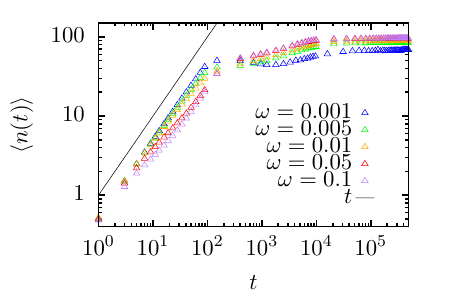}
   \caption{$\langle n(t) \rangle$ versus $t$ for different values of $\omega$. For $t<\tau_1$, $\langle n(t) \rangle$ remains linear at very early times but deviates from linearity at later times as $\omega$ increases, due to the increased number of switching events. The declining trend in the intermediate-time regime is also absent for large $\omega$. Here $\ell=100$ and $\rho=0.5$.
}
   \label{fig:Omega_Comparison}
\end{figure}

In this appendix we present some additional results for different $\omega$ values for the case of single active center fixed at a location and switching between ON and OFF states (which was studied in Sec. \ref{sec:SASS}). We find scaling behavior of $\tau_1$ and $\tau_2$ remains unchanged as $\omega$ is varied. We demonstrate this in Figs. \ref{fig:AR} and \ref{fig:Density} by showing the scaling collapse for fixed $\rho$, different $\ell$ and for fixed $\ell$, different $\rho$, respectively. However, varying $\omega$ does bring in some changes in the data. Whereas growth of $\langle n(t) \rangle$ is linear for $t < \tau_1$ when $\omega$ is small, as $\omega$ increases, the growth does not remain linear all the way up to $t=\tau_1$. Instead it remains linear only up to $t \sim 1/ \omega$ and then becomes slower than linear when the active center starts switching frequently. We have shown this trend in Fig. \ref{fig:Omega_Comparison}. In the intermediate time range $(\tau_1<t\leq\tau_2)$ there was a declining trend observed in $\langle n(t) \rangle$ for small $\omega$ (Figs.~\ref{fig:Scaled_Density_Switch_Late} and~\ref{fig:decline_fig}) but we find as $\omega$ becomes large this trend goes away (Fig.~\ref{fig:Omega_Comparison}). Frequent switching makes the OFF period small and not too many particles can disperse from the compact cluster in that short time.

\section{Steady state cluster size distribution}
\label{app:SS_CSD}

\begin{figure}[htbp]
 \centering
   \includegraphics[width=0.5\linewidth]{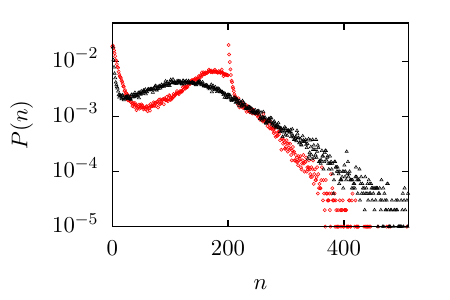}
   \caption{Probability distribution $P(n)$ for particle cluster around an active center. For low density of active centers $(N_a=4)$ shown in red color, $P(n)$ varies non-monotonically for small $n$ with a sharp peak at $n=2\ell$ and for large $n$ it falls off exponentially. For high density of active centers $(N_a=32)$ shown in black color, the sharp peak at $n=2\ell$ vanishes. Here $\ell=100$.}
   \label{fig:CSD}
\end{figure}

 For the moving active center case, the cluster size distribution $P(n)$ shows non-monotonic behavior for small $n$ with a sharp peak at $n=2\ell$ (Fig. \ref{fig:CSD}). For a low density of active centers, the overlap between nearby active zones is minimum and for a large fraction of the trajectories, an active center can exert its influence over a length of $2\ell$, which results in the sharp peak at $n=2\ell$ for $P(n)$. For large $n$, $P(n)$ falls exponentially. For high density of active centers, the overlap between nearby active zones is significant, and an active center rarely gets the opportunity to exert its influence over the length of $2\ell$. In that case, the sharp peak at $n=2\ell$ vanishes.

\section{\texorpdfstring{Weak $\ell$}{l} dependence of \texorpdfstring{$\langle n(t) \rangle$}{<n(t)>} for high density of active centers}
\label{app:l}

\begin{figure}[htbp]
 \centering
\subfloat[]{%
   \includegraphics[width=0.4\linewidth]{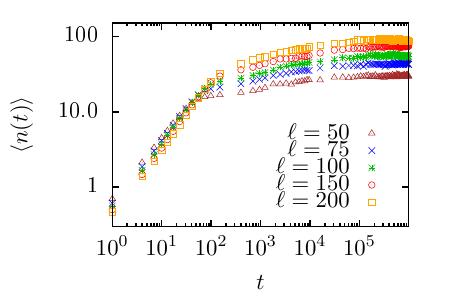}%
   \label{fig:Unscaled_AR_Moving_Overlap_Random}
 } 
 \subfloat[]{%
   \includegraphics[width=0.4\linewidth]{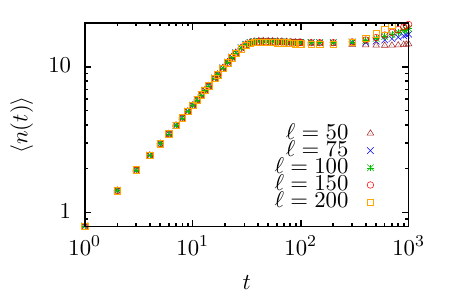}%
   \label{fig:Unscaled_AR_Moving_Overlap_Equispaced}
 }
  \caption{For overlapping active zones: (a) $\langle n(t) \rangle$ at early times shows weak dependence on $\ell$ when active centers are initially placed in a random fashion. (b) The $\ell$ dependence goes away when the active centers are initially placed in an equispaced fashion exactly $L/N_a$ distance apart. Here $N_a=32$, $\rho=0.5$.}
 \label{fig:Scaling_Overlap_Moving_Early_AR}
\end{figure}

In Sec.\ref{sec:MOL}, we have discussed that for high density of active centers, the mean separation between two neighboring active centers is much less than the size of the total active zone $(L/N_a \lesssim 2 \ell)$. Hence, the maximum distance up to which an active center can exert its influence is given by half the distance between two neighboring centers $(L/2N_a)$ and not $\ell$. However, in Fig.~\ref{fig:Scaling_Overlap_Moving_Early_AR}, we see that $\langle n(t) \rangle$ depends on $\ell$ at small $t$. This happens because of random initial placement of the active centers where in some realization there may be a separation larger than $\ell$ between a neighboring pair. Those active centers can attract all particles within their active zone and this causes the $\ell$ dependence in $\langle n(t) \rangle$.

\section{Declining trend in $\langle n(t) \rangle$ for intermediate time}
\label{app:decline}

\begin{figure}[htbp]
 \centering
\subfloat[]{%
   \includegraphics[width=0.4\linewidth]{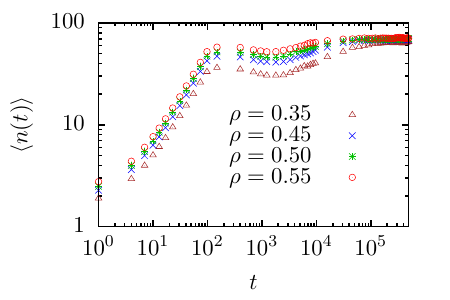}%
   \label{fig:decline_unscaled}
 } 
 \subfloat[]{%
   \includegraphics[width=0.4\linewidth]{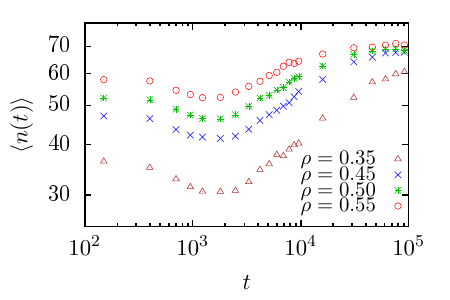}%
   \label{fig:decline_scaled}
 }
  \caption{Declining trend in the intermediate time regime for a single, static and switching active center: (a) $\langle n(t) \rangle$ vs $t$ for different $\rho$ with $\ell$ fixed at $100$. (b) Magnified plot which clearly shows the declining trend in $\langle n (t) \rangle$ which is most prominent for small densities. These data are for $\omega = 0.001$.}
 \label{fig:decline_fig}
\end{figure}

When the active center switches to the OFF state, the particles in its vicinity no longer experience a directional bias toward the center and instead undergo diffusive motion. So, the compact cluster formed during the ON state becomes increasingly porous as holes develop within it. $\langle n(t) \rangle$ ceases to increase at times of order $t\sim 1/\omega$ and even show a declining trend (Fig.~\ref{fig:decline_fig}). This decrease is particularly pronounced at low particle densities $\rho$, where particles can diffuse more rapidly during the OFF period. Once the active center switches back to the ON state, particles that have moved away from the cluster rapidly return to it, provided they remain within the active zone. At the same time, particles from the surrounding bulk diffuse into the active zone and become incorporated into the cluster.

\newpage

\end{document}